\documentclass[11pt]{article}
\usepackage[journal=jcap,stage=submission,logging=stdout]{jsty3-author}
\usepackage{array}
\usepackage{booktabs}

\newcommand{\fastmc}{\texttt{fastmc}}
\newcommand{\Emin}{E_\mathrm{min}}
\newcommand{\Emax}{E_\mathrm{max}}

\title{Accelerated Monte Carlo simulation of gamma and neutron backgrounds in liquid xenon
detectors with Geant4}
\author{a}{A.P. Colijn}{a.p.colijn@nikhef.nl}{0000-0002-3118-5197}
\affiliation{a}{Nikhef and the University of Amsterdam, Science Park 105, 1098 XG Amsterdam,
The Netherlands}
\paperNote{The library is available at \url{https://github.com/acolijn/fastmc-geant4}; this paper
uses release 1.1.0, doi: \href{https://doi.org/10.5281/zenodo.24857908}{10.5281/zenodo.24857908}.
The data points of all figures and tables, and the scripts that draw them, are available at
doi: \href{https://doi.org/10.5281/zenodo.24858305}{10.5281/zenodo.24858305}.}

\abstract{
Estimating the background from radioactivity in the materials of a large liquid xenon
detector with a standard Monte Carlo simulation needs about a billion decays per isotope and component,
because few particles reach the inner fiducial volume. We present \fastmc, a C++ library that
adds to any Geant4 application the variance reduction method of our earlier paper: each photon
is forced to the fiducial volume, to interact there with a deposit inside the energy window,
and to escape, and the probabilities of these steps are kept as a weight. The library combines
this kernel with an unbiased Geant4 simulation of the scatters in the passive materials around
the xenon, extends it to neutrons, and handles decays with several particles, such as
\textsuperscript{60}Co. In a detector of XENONnT size with a titanium cryostat and a water shield, the rates
of single- and double-site events agree with standard Geant4 for 2.6\,MeV gamma rays, \textsuperscript{60}Co and neutrons of 2 to 10\,MeV. For 2.6\,MeV gamma
rays the gain in computing time over standard Geant4 is 400 for single-site and 1600 for
double-site events. It grows with the self-shielding of the fiducial volume, which is larger
in larger detectors, and with the depth inside the fiducial volume, where the standard
simulation gives no events. For neutrons the gain is about 4 to
6 for the whole fiducial volume and grows with depth in the same way.
}

\newcommand{\tabIdentical}{
1\,MeV & ratio & $0.999 \pm 0.005$ & $0.998 \pm 0.014$ \\%
& $\alpha$ & 740 & 4\,300 \\%
1.5\,MeV & ratio & $1.0033 \pm 0.0029$ & $0.982 \pm 0.010$ \\%
& $\alpha$ & 670 & 7\,200 \\%
}
\newcommand{\tabOptions}{
method of ref.~\cite{fastmc1} & ratio & $0.996 \pm 0.004$ & $0.950 \pm 0.013$ \\%
 & $\alpha$ & 660 & 7\,100 \\%
+ shell binding, Doppler broadening & ratio & $1.001 \pm 0.004$ & $0.965 \pm 0.013$ \\%
 & $\alpha$ & 460 & 3\,200 \\%
+ electrons above 10\,keV followed & ratio & $0.997 \pm 0.004$ & $0.977 \pm 0.014$ \\%
 & $\alpha$ & 420 & 2\,400 \\%
}
\newcommand{\tabTl}{
inner vessel & ratio & $1.023 \pm 0.014$ & $1.02 \pm 0.06$ \\%
 & passive scatters off & $0.907 \pm 0.013$ & $0.70 \pm 0.04$ \\%
 & $\alpha$ & 1\,600 & 6\,300 \\%
outer vessel & ratio & $1.000 \pm 0.015$ & $1.04 \pm 0.07$ \\%
 & passive scatters off & $0.778 \pm 0.012$ & $0.58 \pm 0.04$ \\%
 & $\alpha$ & 1\,800 & 6\,600 \\%
}
\newcommand{\tabCo}{
inner vessel & ratio & $0.987 \pm 0.030$ & $0.99 \pm 0.08$ \\%
 & $\alpha$ & 1\,400 & 4\,200 \\%
outer vessel & ratio & $0.940 \pm 0.029$ & $0.97 \pm 0.08$ \\%
 & $\alpha$ & 1\,600 & 5\,000 \\%
inner vessel & companions off & $2.35 \pm 0.07$ & $2.30 \pm 0.19$ \\%
}
\newcommand{\tabNeutron}{
2\,MeV & ratio & $0.974 \pm 0.019$ & $1.029 \pm 0.022$ \\%
 & $\alpha$ & 29 & 40 \\%
5\,MeV & ratio & $1.006 \pm 0.018$ & $0.979 \pm 0.023$ \\%
 & $\alpha$ & 25 & 29 \\%
10\,MeV & ratio & $1.012 \pm 0.019$ & $1.000 \pm 0.023$ \\%
 & $\alpha$ & 31 & 31 \\%
10\,MeV & companions off & $1.253 \pm 0.029$ & $1.23 \pm 0.04$ \\%
}
\newcommand{\tabSize}{
$130 \times 150$ & 5.8 & 4 & 7.8 & 1\,600 & 6\,300 & 29 & 40 \\%
$150 \times 150$ & 7.7 & 5.5 & 7.9 & 1\,700 & 7\,700 & 29 & 39 \\%
$298 \times 297$ & 60.1 & 48 & 10.7 & 4\,000 & 31\,000 & 44 & 69 \\%
$298 \times 396$ & 80.1 & 64 & 11.7 & 5\,000 & 47\,000 & 50 & 79 \\%
}

\let\linenumbers\relax  
\begin{document}

\section{Introduction}

Detectors with a liquid xenon (LXe) target of several tonnes search for dark
matter~\cite{xenonnt_wimp,lz_wimp,pandax_wimp} and for neutrinoless double beta
decay~\cite{exo200,nexo,xlzd}; the next generation will hold 40 to 80
tonnes~\cite{darwin,xlzd}. An important background comes from gamma rays and neutrons
emitted by radioactive nuclides in the materials around the xenon: the cryostat, the
reflector and the photosensors~\cite{xenon_radioassay,lz_cleanliness,xenonnt_radiopurity}. The
xenon shields itself: a particle from outside has to cross tens of centimetres of xenon to
reach the fiducial volume (FV), interact there, and leave no other signal in the detector.
Only a very small fraction of the emitted particles does so. In a dark matter search such
an event is a single site deep inside the xenon, at low energy; neutrons give nuclear recoils
like the signal, and gamma rays electronic recoils, most of which the ratio of charge to light
rejects. For neutrinoless double beta decay it is a single site at 2.46\,MeV, a window not studied in
this paper. Events with two or more sites are rejected, but are used to check the background model. In a standard simulation of the detector of our earlier
paper~\cite{fastmc1}, $10^{9}$ primaries of 1\,MeV give 17\,000 single-site and 2700 double-site events below
250\,keV, and the fraction decreases exponentially with the size of
the detector. The experiments estimate these backgrounds with standard Geant4
simulations~\cite{lux_backgrounds,xenon1t_reach,lz_sim,xenonnt}, for XENON1T with about $10^{9}$
decays per component and isotope~\cite{xenon1t_reach}; such a
simulation spends almost all of its time on particles that never give a background event, and
it gives few or no events in the inner part of the fiducial volume.

Variance reduction is standard in radiation transport~\cite{lux_koblinger}. Codes for reactor
and shielding calculations offer forced collisions, point and ring detectors, weight windows
and importance splitting~\cite{mcnp63}. Geant4 provides importance splitting and weight windows
by geometry cell, and a generic biasing framework with, for example, a forced-collision
operator~\cite{geant4_2006,geant4_2016}. Importance biasing
in Geant4 has been applied to the background of SuperCDMS, with an efficiency gain of the
order of $10^{4}$ for gamma rays and up to 500 for neutrons~\cite{zatschler}, for detectors
behind a passive lead shield in which any hit counts. LZ simulates the gamma rays from the
cavern rock in stages, resampling the particles that survive each stage~\cite{lz_sim}. These
methods bring particles through a shield. The background in a liquid xenon detector needs more:
the particle has to interact in the fiducial volume with a given number of sites, deposit an
energy in a narrow window, and leave without a further deposit in the active xenon. Each of
these conditions is rare. Splitting helps only on the way in, while the way out through the
active xenon is as long, and a method that biases only the transport still spends most of its
time on events that fail one of the conditions. Splitting is therefore a complement, useful
where the particle has to cross thick passive material, or the xenon skin at low energy
(section~\ref{sec:energy}).

In ref.~\cite{fastmc1} we introduced a variance reduction technique for gamma rays that
imposes all of these conditions. Every photon is transported to the fiducial volume, forced
to interact there, forced to deposit an energy inside the window of interest, and made to leave
the detector; the probability of each step is kept as a weight. That work was a proof of
principle: a Python code, a bare cylinder of xenon, photons starting at the surface of the
xenon, and gamma rays only.

This paper presents the method in a form that can be used for a real detector. It is
implemented as a C++ library, \fastmc, for Geant4~\cite{geant4,geant4_2006,geant4_2016}, and
works in any Geant4 geometry. Photons now start where they are emitted, inside the detector
materials, and their scatters in the passive materials between the source and the xenon are
included; these turn out to give 9 to 42\,\% of the event rate. The method is extended to
neutrons. Sources are simulated as they are: an isotope or a decay chain, with all particles
of a decay seen together by the detector. The library is added to an existing Geant4
application with one line of code and is steered by macro commands. The transport kernel is
our own code and not an operator of the Geant4 biasing framework: it reproduces the method of
ref.~\cite{fastmc1} exactly, and it keeps every weight factor separately in the output, so that
each can be checked on its own.

Section~\ref{sec:method} describes the method, section~\ref{sec:physics} the physics and the
software, section~\ref{sec:results} the validation against standard Geant4, and
section~\ref{sec:performance} the gain as a function of energy, detector size and depth in the
fiducial volume.

\section{Method}\label{sec:method}

The method has two parts. Inside the xenon a \emph{kernel} replaces the standard simulation:
it forces the particle to the fiducial volume, to interact there and to escape, and gives the
event a weight. Outside the xenon the particle is followed by standard Geant4, and the kernel
is started from every point where it scatters.

\subsection{Geometry and events}

A Geant4 application describes the detector as a set of volumes: each volume is a solid, such
as a cylinder or a box, made of one material and placed inside a larger volume, up to the
\emph{world} that contains everything. \fastmc{} uses this geometry as it is: it follows its
rays through the volumes with the Geant4 navigator and takes the materials from it, so that
the library works with any detector that Geant4 can describe. The user only tells the library,
by macro commands, what role each volume plays. There are three classes. The \emph{fiducial
volume} is where the events of interest lie. \emph{Active} volumes are those where an energy deposit is
seen by the detector: the xenon target, which contains the fiducial volume, and for example a
xenon skin, a layer of xenon around the target that serves as a veto. All other volumes are \emph{passive}. The fiducial volume can be any solid at any place;
no symmetry is assumed anywhere. An \emph{interaction} is a Compton scatter, an absorption or
a pair production of a photon, or a hadronic interaction of a neutron. A \emph{site} is a
place of energy deposit as the detector sees it: interactions closer than a resolution
distance are merged into one site. The kernel simulates interactions; the merging into sites
is left to the user, and the output has the position and the energy of every interaction.
An event of interest has $n$ sites in the fiducial volume, a summed energy deposit in a window
$[\Emin,\Emax]$, and no deposit in an active volume outside the fiducial volume.

\subsection{The kernel for gamma rays}\label{sec:kernel}

The kernel is the method of ref.~\cite{fastmc1}. It takes a photon with a start point, a
direction and an energy, and returns one weighted event with a given number $n$ of
interactions. If the line along the direction does not cross the fiducial volume there is no
event. Otherwise, with $\mu$ the attenuation coefficient without Rayleigh scattering (Compton
scattering, photoelectric effect and pair production):
\begin{enumerate}
\item \emph{Transport.} The photon is placed at the entry of the fiducial volume with weight
      $p_1 = \exp(-\tau_1)$, where $\tau_1 = \sum_i \mu_i L_i$ is the number of mean free paths in all
      materials between the start point and the entry.
\item \emph{Forced interaction.} With $L$ the length of the line inside the fiducial volume, the
      weight is the probability of an interaction there, $p_2 = 1-\exp(-\mu L)$, and the point
      of interaction is drawn from the exponential distribution truncated at $L$. If the line
      leaves the fiducial volume and enters it again, the library sums over the crossings.
\item \emph{Energy window.} The deposit at each interaction is restricted so that the sum of
      all deposits can still end in the window $[\Emin,\Emax]$. A Compton scatter that is not
      the last interaction may deposit at most $\Emax$ minus the energy already deposited. The
      last interaction must bring the sum into the window, and absorption (photoelectric effect
      or pair production) is allowed only as the last interaction, and only if the sum is then
      in the window. The weight $p_3$ is the probability that the interaction gives an allowed
      deposit: the Compton fraction $\mu_\mathrm{C}/\mu$ times the Compton probability of an
      allowed deposit, plus the absorption fraction if absorption is allowed. The final state
      is drawn from the allowed ones. The lower limit $\Emin$ is new with respect to
      ref.~\cite{fastmc1}.
\item \emph{Escape.} After the last interaction the scattered photon has to leave without a
      further interaction in an active volume, with weight $p_4 = \exp(-\tau_\mathrm{esc})$; $\tau_\mathrm{esc}$
      is the number of mean free paths along the outgoing line in the active volumes only, the fiducial
      volume included (an interaction there would add a site).
\end{enumerate}
For $n$ interactions steps 2 and 3 are repeated along the new direction, with the number of
mean free paths counted from the previous interaction; $p_2$ and $p_3$ are then the products over the
interactions. The event weight is $w = p_1 p_2 p_3 p_4$. Each factor is the probability of
the corresponding step in the standard simulation, and the next step is sampled from the
standard distribution conditioned on that step, so that the expectation of $w$ over the kernel
events of one start point is the probability that the photon, flying from that point, makes
an event of the selection with $n$ interactions. The classes of exactly 1, 2, 3, \ldots\
interactions are simulated side by side from every start point and do not overlap; histories
with more interactions than the largest simulated class are not included. The rate
per primary of a selection is the sum of the weights of the selected events divided by the
number of primaries.

Rayleigh scattering does not change the energy. Optionally, the kernel follows it on the photon
path: along each flight the places of Rayleigh scatters are drawn from the Rayleigh attenuation
coefficient as in a standard simulation, and the path continues in the new direction; the
weights are computed along this bent path with $\mu$ as above. Once the optical depth of the
other processes in the active volumes, counted from the start of the path, passes 50, no more
Rayleigh scatters are drawn; this changes the weight of a kernel call by at most $e^{-50}$ and avoids the long
random walk of photons that cannot reach the fiducial volume anyway. Without the option the path is
straight.

When the electrons are followed (section~\ref{sec:physics}), energy can leave the site, by an
electron that escapes from the fiducial volume or by bremsstrahlung, so that the deposit seen by
the detector is lower than the energy transferred at the interaction. Events whose transfer is above $\Emax$ and
whose deposit is inside the window are then not sampled. To include them the kernel samples up
to $\Emax$ plus a margin (in the limits of step 3, $\Emax$ is then replaced by $\Emax$ plus the
margin) and the window is applied to the deposit after the electron transport.
With Doppler broadening the deposit is not fixed by the angle: the range of the angle is widened
by the largest Doppler shift, and events whose deposit falls outside the limits are dropped,
with the weight of the range that was sampled. For pair production the electron and the
positron are followed, so that escaping annihilation photons are accounted for.

\subsection{Scatters in passive materials}\label{sec:walker}

\begin{figure}[t]
\centering
\includegraphics[width=0.95\textwidth]{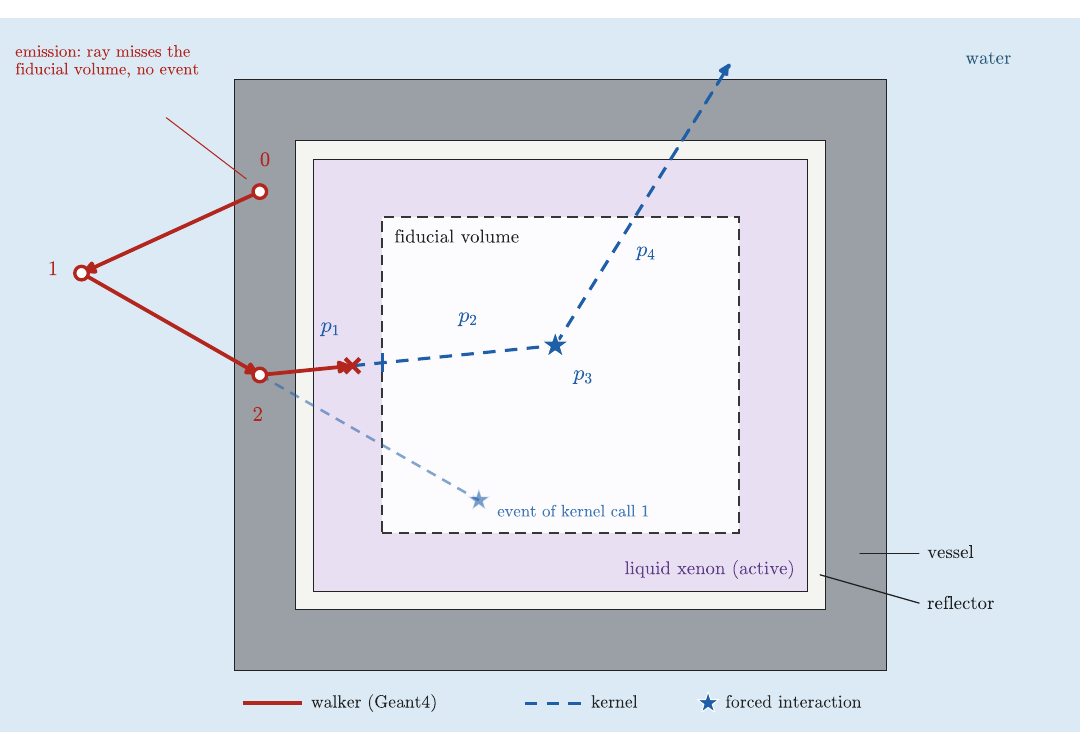}
\caption{The walker and the kernel in a shielded detector (not to scale). The walker (solid
line) is emitted in the vessel (0), scatters in the water (1) and in the vessel (2), and is
stopped at its first interaction in the xenon (cross). At each of the three start points
the kernel (dashed lines) is called along the direction of the walker after that point (at 1, the line through 2, continued as the light dashed line). At 0
this direction misses the fiducial volume: no event. The calls at 1 and 2 each give a
weighted event; for the call at 2 the weights $p_1$ to $p_4$ are shown: transport to the
fiducial volume, forced interaction, energy window, and escape from the xenon.}\label{fig:sketch}
\end{figure}

In ref.~\cite{fastmc1} the photons started at the surface of the xenon. In a detector they
start inside a passive material, and many reach the fiducial volume only after one or more
scatters there. These paths are included with a \emph{walker}: the photon itself, followed by
standard Geant4 without any bias (figure~\ref{fig:sketch}, solid line). The kernel is called at
the point of emission (0 in the figure) and after every interaction of the walker in a
passive material (1 and 2), with the position, direction and energy of the photon at that
point. A call along a direction that misses the fiducial volume, as at 0, gives no event. The
walker goes on through any volume, also through xenon that it crosses without interaction,
and is stopped at its first interaction in an active volume (cross).

The walker itself carries no weight and is never scored; only the kernel events that it starts
are weighted, and the rate follows from their weights as in section~\ref{sec:kernel}. Every path
of the photon is counted once. The kernel event from a start point holds the paths in which the
next interaction is in the fiducial volume; the walker goes on from that point only if its next
interaction is not in an active volume, and then gives the next start point. Since the walker
is a standard simulation, it reaches each start point with the right probability. A Rayleigh
scatter of the walker is not a start point and does not stop it: with the Rayleigh option the
kernel samples Rayleigh scatters on its own path, and without it the kernel path is straight, which
neglects the change of direction by Rayleigh scattering on the way to the fiducial volume.
Photons made in passive materials by secondary particles (bremsstrahlung, annihilation,
fluorescence) are walkers as well.

\subsection{Neutrons and follow-out}\label{sec:neutrons}

For neutrons the kernel forces the transport ($p_1$), the interactions in the fiducial volume
($p_2$) and uses the escape weight ($p_4$) in the same way, with the sum of the macroscopic
cross-sections of all hadronic processes of the physics list for neutrons (elastic and
inelastic scattering, capture, fission) in place of $\mu$. The kernel is not called for
neutrons below 10\,keV, which cannot give a xenon recoil above 0.3\,keV; Geant4 still follows
them. As for gamma rays, the neutron is a
walker in the passive materials (section~\ref{sec:walker}), and gamma rays that it makes there,
by inelastic scattering or capture, are walkers as well. The neutron kernel differs from the
gamma kernel in two respects.

The recoil energy is not biased. A neutron of 1\,MeV gives at most 30\,keV to a xenon
nucleus, so that the recoils of MeV neutrons fall in the range of a dark matter search
without a selection. There is no $p_3$: the final state of a forced interaction is sampled by
the Geant4 process, and the recoil energy is selected in the analysis.

A neutron loses little energy in xenon and often comes back after a scatter in the materials
around it. A straight-line escape weight ignores this. The weight $p_4$ is therefore taken
only up to the point where the neutron leaves the active volume, and from there the neutron
is followed by standard Geant4 with the weight of the event (\emph{follow-out}). A deposit that
it makes in an active volume outside the fiducial volume rejects the event; a deposit inside
is added as a site. The follow-out is a standard simulation conditioned on the kernel
history and adds no bias. The factor $p_4$ in the output is then the probability of no interaction
up to the exit of the active volume, not the full escape probability.

The same follow-out is available for gamma rays, and it is needed in a detector with a
cryostat. A gamma ray that leaves the xenon after its last interaction can scatter back from
the vessels or the water around them and deposit energy in the skin, which rejects the event.
The straight-line weight does not see this. For 2.615\,MeV gamma rays from the inner vessel of
the detector of section~\ref{sec:detector} the straight-line weight gives a rate of
single-site events $1.36 \pm 0.02$ times the standard simulation, and of double-site events
$1.31 \pm 0.08$ times; with the follow-out the ratios are $1.023 \pm 0.014$ and
$1.02 \pm 0.06$ (table~\ref{tab:validation}). In a
bare xenon cylinder, as in ref.~\cite{fastmc1}, nothing comes back and the two choices are the
same.

\subsection{Sources with several particles}\label{sec:companions}

Every gamma ray and every neutron of a decay starts the kernel where it is created, and rates
are given per decay. The particles of a decay are seen together by the detector: a
single-site event of one gamma ray of $^{60}$Co is a background event only if the other
gamma ray leaves nothing in the xenon. We call the other particles of the same decay, and for a neutron the gamma rays of its
interactions, the \emph{companions} of a particle. With the companion option every particle of the event
is, besides starting the kernel, followed by standard Geant4 into the active volumes, beyond the
point where its walker would stop. Its
deposits within a time window (1\,ms by default) are applied to the kernel events of the
\emph{other} particles of the decay: a deposit outside the fiducial volume rejects the event,
a deposit inside adds a site. The option is on by default for events with a primary neutron
and must be switched on for gamma sources with more than one particle per decay; it is on in
all simulations of this paper. The method is unbiased because the kernel weight is the
probability that one particle makes its interactions, and the Geant4 fate of the other
particles, simulated with their correlations as Geant4 gives them, is a fair sample of what they
do. The same mechanism handles an electron that a scatter in the reflector sends into the xenon.

One case needs a correction. If $m$ particles of a decay that each start the kernel (for
example both gamma rays of $^{60}$Co) all leave sites in the fiducial volume, the same
configuration of sites is held by the kernel events of each of them, with the sites of the
others added. Each of these $m$ events therefore gets the weight factor $p_m = 1/m$, stored
with the other factors. Sites of the beta particle itself do not count in $m$; photons that it
makes in passive materials are walkers and do. We found this correction after the simulations
of this paper were made, and the library has it from release 1.1.0. In a
check with the settings of the $^{60}$Co simulations of section~\ref{sec:multi}, none of the
$1.5\times10^{5}$ selected kernel events from $10^{5}$ decays has $m > 1$: two particles of a
decay rarely both make sites in the fiducial volume with a summed deposit below 250\,keV and no
deposit elsewhere, so that the $^{60}$Co results of this paper are not affected. Without an
energy window the correction changes the rates of double-site
events by $3\times10^{-4}$ and of triple-site events by $4\times10^{-3}$.

\subsection{Acceleration factor and gain in computing time}\label{sec:alpha}

For a simulation of $N$ primaries the relative statistical error of a rate is $c/\sqrt{N}$.
As in ref.~\cite{fastmc1} the acceleration factor is the ratio of the numbers of primaries
that the standard and the accelerated simulation need for the same relative error,
\begin{equation}
\alpha = \frac{N_\mathrm{std}}{N_\mathrm{acc}} = \frac{c^2_\mathrm{std}}{c^2_\mathrm{acc}} .
\end{equation}
We calculate $c^2 = \langle x^2\rangle / \langle x\rangle^2 - 1$ directly, with $x$ the summed
weight of the selected events of one primary. In the standard simulation a primary gives at
most one event of a selection, so that $x$ is 0 or 1 and $c^2_\mathrm{std} = (1-R)/R$ with $R$ the rate per primary. We take $R$ from the
accelerated simulation itself, so that $\alpha$ follows from an accelerated simulation alone
and is defined in the same way where no standard simulation exists. The gain in computing time
is
\begin{equation}
G = \alpha \, \frac{t_\mathrm{std}}{t_\mathrm{acc}} ,
\end{equation}
with $t$ the computing time per primary. The statistical error of $c^2_\mathrm{acc}$ is not
computed, and $\alpha$ is quoted to two significant digits. The weights have a long tail, so
that a small sample tends to underestimate $c^2_\mathrm{acc}$ and to overestimate $\alpha$.

In ref.~\cite{fastmc1} we quoted $\alpha = 1800$ at 1.5\,MeV. That value came from a fit of
$c/\sqrt{N}$ to the spread of ten runs, which gave only a qualitative description. With the
definition above the Python code of ref.~\cite{fastmc1} gives $\alpha = 666$ for that
geometry and selection, and \fastmc{} gives 670 (table~\ref{tab:bare}).

\subsection{Limits}\label{sec:limits}

The kernel particle must leave no deposit in an active volume outside the fiducial volume:
an event in which it leaves a small energy there, below the threshold of a veto, is not
simulated. Compton scattering takes the incoherent scattering function $S(x)$ (table~\ref{tab:physics}) from the
low-energy data of Geant4 for the element of the fiducial volume, so that any element can be
used; compounds are not implemented. When interactions are merged into sites (3\,mm
in this paper), $n$ sites can also come from more than $n$ interactions, and histories with more
interactions than the kernel simulates (four for gamma rays, three for neutrons) are missing.
The triple-site rates were 4\,\% low for gamma rays without an energy window and 5 to 7\,\% low
for neutrons of 2 and 10\,MeV (data package), possibly for this reason; triple-site events are
not validated in this paper.

\section{Physics and software}\label{sec:physics}

\subsection{Physics}

Table~\ref{tab:physics} lists the physics of the kernel. The incoherent scattering function
$S(x)$ is read from the low-energy data of Geant4; for xenon these are the values of
ref.~\cite{hubbell} used in ref.~\cite{fastmc1}. Everything outside the kernel (the
walker, followed particles, companions) is simulated by the physics list of the application.

\begin{table}[t]
\centering
\caption{Physics of the kernel: what it does by default, and the options (off by
default).}\label{tab:physics}
\small
\begin{tabular}{@{}l>{\raggedright\arraybackslash}p{0.4\textwidth}>{\raggedright\arraybackslash}p{0.32\textwidth}@{}}
\toprule
Process & Default & Option \\
\midrule
Gamma attenuation & Coefficients of the physics list of the application, as used by its tracking & -- \\
Compton scattering & Klein-Nishina $\times$ $S(x)$ from the low-energy data of Geant4 & Shell binding and Doppler broadening \\
Photoelectric effect & Photon energy deposited at the site & -- \\
Pair production & Energy deposited at the site & Electron and positron followed by Geant4 \\
Rayleigh scattering & Not simulated (straight path) & Followed on the photon path \\
Electrons & Deposited at the site & Followed by Geant4 above a threshold (200\,keV by default; 10\,keV in this paper), with positrons \\
Neutrons & Cross-sections and final states of the physics list; secondary gamma rays followed by Geant4 & -- \\
\bottomrule
\end{tabular}
\end{table}

The kernel reads the attenuation coefficients per process and material from the tables of the
Geant4 tracking (through \texttt{G4EmCalculator}): these differ from the cross-sections of the
underlying models by up to about one percent, and with the model values the kernel differed
from standard Geant4 by up to 2.7\,\% per event class. For neutrons the kernel has no physics of
its own, so that a different physics list needs no change of the library.

The local deposit of the Compton electron is adequate for deposits up to about 100\,keV. For
MeV deposits the option to follow electrons is needed: at 2.615\,MeV the rate of full-energy
events is 9\,\% too high without it. The simulations of sections~\ref{sec:detector}
to~\ref{sec:performance} follow electrons above 10\,keV and sample the window with a margin of
30\,keV above $\Emax$ (section~\ref{sec:kernel}). We checked the margin at 1\,MeV with a window
of 0 to 250\,keV: without a margin the rate is $0.995 \pm 0.009$ of the rate with an
unrestricted sampling. For a window far above the Compton edge region, fed by escaping
annihilation photons, the margin must reach the photon energy: at 2.615\,MeV with a window of 1
to 2\,MeV the rate without it is 14\,\% low. Energy carried away by a photon of more than the
margin, such as a xenon K$_\beta$ X-ray (34\,keV) escaping from the fiducial volume, is not
covered.

\subsection{Software}

The library is an add-on to an existing Geant4 application. The geometry, the primary
generator and the physics list stay as they are. The source can be any Geant4 primary
generator: single particles, an isotope as an ion with its decay, decay chains, or an energy
spectrum from a file. The second line below registers the library
with the physics list:
\begin{verbatim}
    auto* physicsList = new Shielding;
    physicsList->RegisterPhysics(new FmcPhysics);
    runManager->SetUserInitialization(physicsList);
\end{verbatim}
and the simulation is steered by macro commands:
\begin{verbatim}
    /fastmc/enable true
    /fastmc/active/addMaterial LXe
    /fastmc/fv/cylinder 57 134 0 0 0 cm
    /fastmc/window 0 250 keV
    /fastmc/nscatter 1 2 3
    /fastmc/output/file events.h5
\end{verbatim}
Active volumes are named by volume, by name pattern or by material. The fiducial volume is a
cylinder (radius, full height and centre, as in the example), a box, or the solid of an existing
volume. Every part of the method has a switch:
the kernel, the scatters in passive materials, the follow-out and the companions.
With \texttt{/fastmc/enable false} the application runs as before. A reference mode scores
standard Geant4 events with the same selection and in the same output format, so that a user
can validate the method in a new geometry with a relaxed selection.

The output (HDF5, optionally ROOT) has one row per interaction site, with the weight of the
event and the factors $p_1$ to $p_4$ and $p_m$ separately, and a table with the scatters of the walker
in passive materials, from which the contribution of each material follows.

The library needs Geant4 11.0 or later and is distributed under the BSD 3-Clause License. It is
available at \url{https://github.com/acolijn/fastmc-geant4}, with the example application of
this paper; the documentation is at \url{https://acolijn.github.io/fastmc-geant4/}. This paper
uses release 1.1.0~\cite{fastmc_release}, archived on Zenodo. The library has no parts specific
to xenon: the example application also runs with a liquid argon target, and a technical test
with 1\,MeV gamma rays and the same physics in both simulations (no $S(x)$, no Rayleigh
scattering) gives kernel/Geant4 ratios within 3\,\% of one. A validation for argon
detectors is left for future work.

\section{Validation}\label{sec:results}

All simulations of this section and the next were made with Geant4~11.3.2 and a version of
\fastmc{} whose transport and weights are identical to release 1.0.0. Release 1.1.0 changes only
cases outside these simulations; checks with it agree with these runs (data package). The settings of every
run and the data points of every figure and table are in the data package (title footnote).
Ratios of rates are given with the statistical errors of both simulations added in quadrature.

\subsection{A simple geometry}\label{sec:options}

We take the geometry of ref.~\cite{fastmc1}: a cylinder of liquid xenon of radius 65\,cm and
height 150\,cm in vacuum, a fiducial volume of radius 57\,cm and height 134\,cm, and photons
that start on the surface of the cylinder; the summed deposit is below 250\,keV. With the same
physics on both sides (standard electromagnetic models of Geant4 without Rayleigh scattering,
free Compton kinematics in the kernel, a site per interaction) any difference comes from the
weights. With 2 to $4\times10^{9}$ standard and $10^{8}$ accelerated primaries per energy, all
ratios agree with one (table~\ref{tab:bare}), for single-site events at 1.5\,MeV to 0.3\,\%.

With the Livermore models of Geant4 and all particles followed, the standard simulation
has physics that the method of ref.~\cite{fastmc1} leaves out: the binding of the electrons
and their motion in the atom, and the transport of the Compton electron, which can leave the
site or radiate. Table~\ref{tab:bare} shows the effect at 1.5\,MeV in the bare cylinder,
with energy deposits closer than 3\,mm merged into one site on both sides. Single-site events
agree within 0.4\,\% with every kernel. For double-site events the method of
ref.~\cite{fastmc1} is 5\,\% low; shell binding with Doppler broadening and the transport of the
electrons above 10\,keV bring the ratio to $0.977 \pm 0.014$. The electrons matter most for
the sites that a Compton electron or its bremsstrahlung adds or moves. The options lower the
acceleration factor from 660 to 420 for single-site and from 7100 to 2400 for double-site
events (table~\ref{tab:bare}): the windows of the angle are wider, and the electrons and
the photons they radiate spread the weight over more event classes.

\begin{table}[t]
\centering
\caption{Gamma rays in the bare xenon cylinder, summed deposit below 250\,keV: ratio of the
rates of the accelerated and the standard simulation, and acceleration factor $\alpha$. Top:
identical physics on both sides, standard $2\times10^{9}$ (1\,MeV) and $4\times10^{9}$ (1.5\,MeV)
primaries, accelerated $10^{8}$. Bottom: physics options of the kernel at 1.5\,MeV against
Geant4 with the Livermore models, standard $2\times10^{9}$ primaries, accelerated $10^{8}$,
$5\times10^{7}$ and $2\times10^{7}$ (top to bottom). The numbers of standard events are in the data
package.}\label{tab:bare}
\small
\begin{tabular}{llcc}
\toprule
 & & 1 site & 2 sites \\
\midrule
\multicolumn{4}{l}{\emph{identical physics}} \\
\tabIdentical
\midrule
\multicolumn{4}{l}{\emph{physics options of the kernel, 1.5\,MeV}} \\
\tabOptions
\bottomrule
\end{tabular}
\end{table}

\subsection{The shielded detector}\label{sec:detector}

\begin{figure}[t]
\centering
\includegraphics{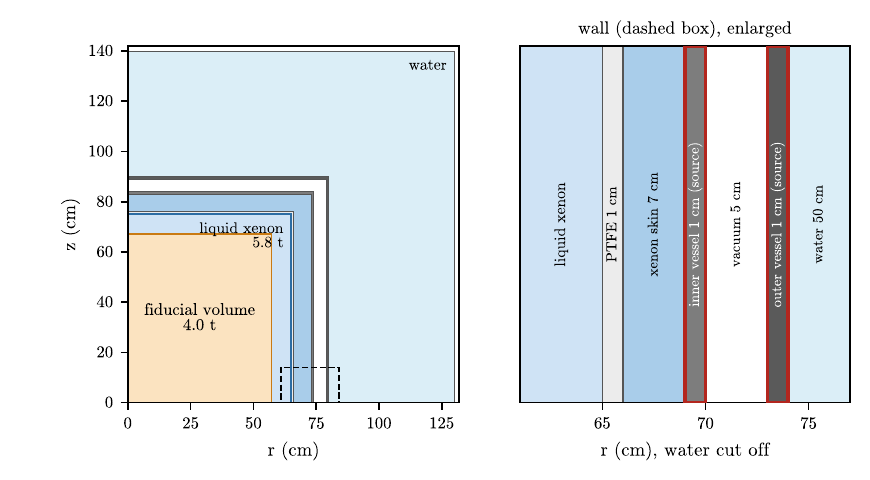}
\caption{The detector of sections~\ref{sec:detector} to~\ref{sec:performance}: a quarter of
the cross-section, and the wall enlarged. The sources are in the titanium vessels
(red).}\label{fig:geometry}
\end{figure}

All further results are for one shielded detector with the size of XENONnT (figure~\ref{fig:geometry}).
The target of liquid xenon (2.9\,g/cm$^3$) has a radius of 65\,cm and a height of 150\,cm
and holds 5.8\,t. It is surrounded by 1\,cm of PTFE, a xenon skin of 7\,cm, a titanium
cryostat with two walls of 1\,cm and 5\,cm of vacuum between them, and 50\,cm of water. The
target and the skin are active volumes. The fiducial volume of 4.0\,t has a xenon self-shielding
of 7.8\,cm: that thickness of target xenon separates it from every face of the target. The layers are those of a generic detector, not the
design of XENONnT. Sources are uniform in the inner or the outer vessel.

The standard simulation uses the Livermore electromagnetic models, with Rayleigh scattering,
and the \texttt{Shielding} list for hadrons; energy deposits closer than 3\,mm are merged into one
site. The accelerated simulation has all physics options of section~\ref{sec:options} (table~\ref{tab:physics}), the
Rayleigh scattering on the kernel path, the follow-out of all particles, the scatters in
passive materials, and the companions. The kernel simulates classes of 1 to 4 interactions for
gamma rays, 1 to 5 for $^{60}$Co and 1 to 3 for neutrons.

\subsection{The full spectrum}\label{sec:full}

\begin{figure}[t]
\centering
\includegraphics{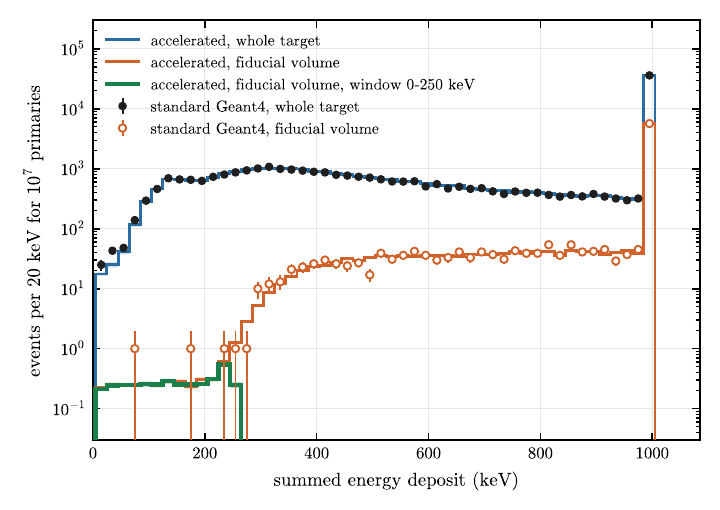}
\caption{Single-site spectrum of 1\,MeV gamma rays from the inner vessel, without energy
window, in bins of 20\,keV, for the whole xenon target (blue, filled points) and the fiducial
volume (orange, open points). Points: standard Geant4; histograms: accelerated simulation; $10^{7}$
primaries for each of the four. Green: the accelerated simulation of the fiducial volume with the
window of 0 to 250\,keV ($4\times10^{6}$ primaries, scaled to $10^{7}$).}\label{fig:full}
\end{figure}

Figure~\ref{fig:full} compares the full single-site spectrum, up to the full-absorption peak,
for gamma rays of 1\,MeV from the inner vessel. The energy window of the kernel is switched off
here, so that every deposit is kept. It shows the whole xenon target taken as the fiducial
volume, and the fiducial volume of 4.0\,t. The accelerated
simulation reproduces the full-absorption peak and the Compton continuum, and in the fiducial
volume it agrees with the few standard events below 300\,keV. The ratio of the single-site rates over the full spectrum is
$1.012 \pm 0.005$ for the target and $0.988 \pm 0.012$ for the fiducial volume.

This comparison checks the physics, not the gain: without a window
the acceleration factor is only 2.7 (target) and 22 (fiducial volume), and with the window of 0
to 250\,keV (green curve) it is 1400.

\subsection{\texorpdfstring{Gamma rays of 2.6\,MeV}{Gamma rays of 2.6 MeV}}

\begin{table}[t]
\centering
\caption{The shielded detector: ratio of the rates of the accelerated and the standard
simulation, and acceleration factor $\alpha$. Gamma rays and $^{60}$Co: summed deposit below
250\,keV, sources in the inner or the outer vessel; standard $4\times10^{9}$ (2.615\,MeV) and
$2\times10^{9}$ ($^{60}$Co) primaries, accelerated $2\times10^{7}$. Neutrons: nuclear recoils
only, 1 to 100\,keV, inner vessel; standard $2\times10^{7}$, accelerated $2\times10^{6}$.
Passive scatters off: the kernel started only at the emission ($10^{7}$ primaries). Companions
off: the other particles of the decay, or the gamma rays of the neutron interactions, not used
($5\times10^{6}$ and $5\times10^{5}$). The rows ``passive scatters off'' and ``companions off'' are tests that leave out a part of the
method, and their ratios are expected to differ from one. The numbers of standard events are in the data
package.}\label{tab:validation}
\small
\begin{tabular}{llcc}
\toprule
 & & 1 site & 2 sites \\
\midrule
\multicolumn{4}{l}{\emph{gamma rays of 2.615\,MeV}} \\
\tabTl
\midrule
\multicolumn{4}{l}{\emph{$^{60}$Co}} \\
\tabCo
\midrule
\multicolumn{4}{l}{\emph{neutrons}} \\
\tabNeutron
\bottomrule
\end{tabular}
\end{table}

The line of $^{208}$Tl at 2.615\,MeV is the most penetrating gamma ray of the natural decay
chains. Table~\ref{tab:validation} compares the rates of events with a summed deposit below
250\,keV for photons from the inner and from the outer vessel; the single- and double-site rates
agree (section~\ref{sec:summary}).

The scatters in passive materials give 9\,\% of the single-site and 30\,\% of the double-site
events from the inner vessel, and 22\,\% and 42\,\% from the outer vessel: a kernel started
only at the point of emission would underestimate the background by these amounts. The
acceleration factor is 1600 (single sites) and 6300 (double sites) for the inner vessel, 1800
and 6600 for the outer. The accelerated simulation takes 0.86\,ms per primary and the
standard one 0.22\,ms, so that the gain in computing time for the inner vessel is $G = 400$ and
1600 (520 and 1900 for the outer). The kernel itself, with 26 calls per
primary, takes a quarter of this time; the rest is Geant4 tracking of the walkers, the
companions, and the follow-out and electrons of the kernel events.

\begin{figure}[t]
\centering
\includegraphics[width=0.8\textwidth]{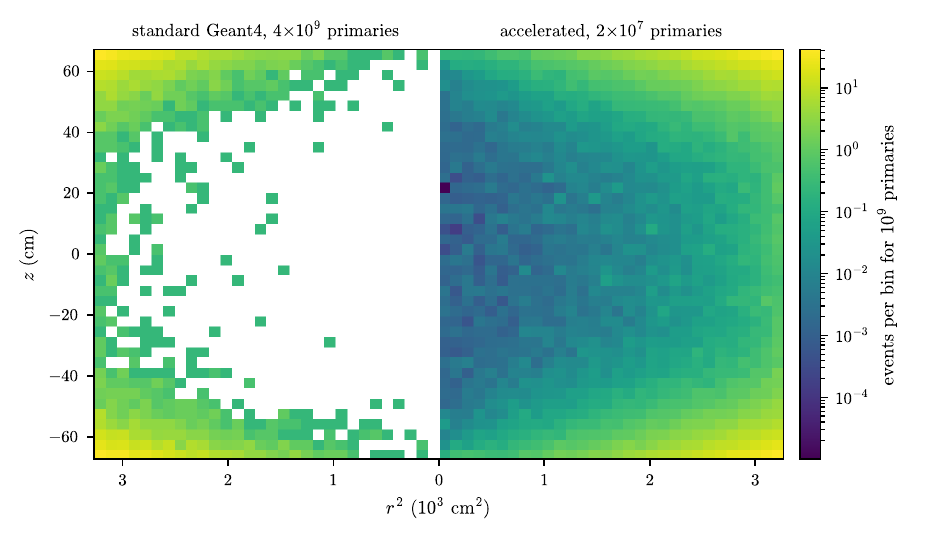}\\[1ex]
\includegraphics[width=0.8\textwidth]{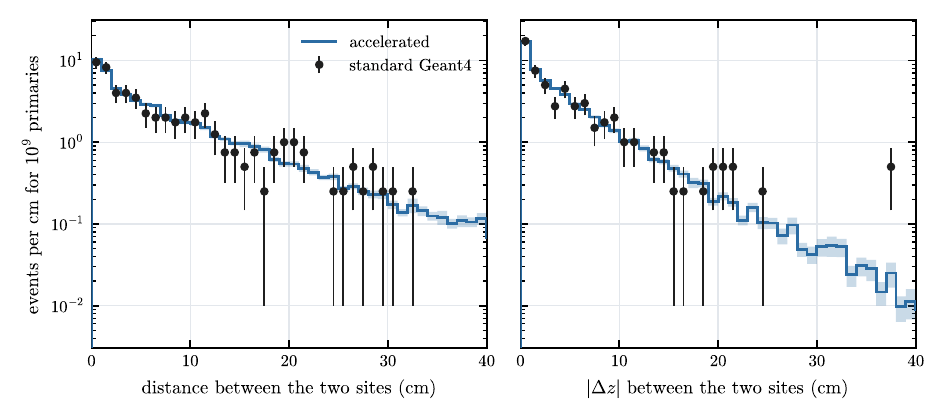}
\caption{2.615\,MeV gamma rays from the outer cryostat vessel, summed deposit below 250\,keV.
Top: single-site events in the fiducial volume against $r^2$ and $z$ of the site (bins of
equal volume, 1150\,cm$^3$); left, mirrored: standard Geant4; right: accelerated simulation;
one colour scale; white bins have no event. Bottom: double-site events, distance between the
two sites (left) and its component along $z$ (right); points: standard Geant4; histogram:
accelerated simulation with a band for its statistical error.}\label{fig:single}
\end{figure}

The rates alone do not show where the events are. Figure~\ref{fig:single} (top) shows the positions of the
single-site events from the outer vessel. With $4\times10^{9}$ primaries the standard
simulation has 4700 events, nearly all within a few centimetres of the surface of the fiducial
volume; most bins in the inside are empty. The accelerated simulation, with 200 times fewer
primaries, fills every bin and follows the rate down by four orders of magnitude toward the
centre. Figure~\ref{fig:single} (bottom) shows the distance between the two sites of double-site
events, in three dimensions and along $z$, the direction in which the detector separates sites best (from the drift time of
the ionisation electrons). The standard simulation has 220 such events; the two agree where it has them,
and the accelerated simulation continues the distributions to separations of 40\,cm.

\subsection{Multi-particle sources}\label{sec:multi}

The source is given to Geant4 as a radioactive ion at rest that Geant4 decays, with companions
(section~\ref{sec:companions}); any isotope or chain that Geant4 can decay is handled in the
same way. We take $^{60}$Co as an example: a $\beta^-$ decay followed by two gamma rays of 1.17
and 1.33\,MeV.

\begin{figure}[t]
\centering
\includegraphics[width=\textwidth]{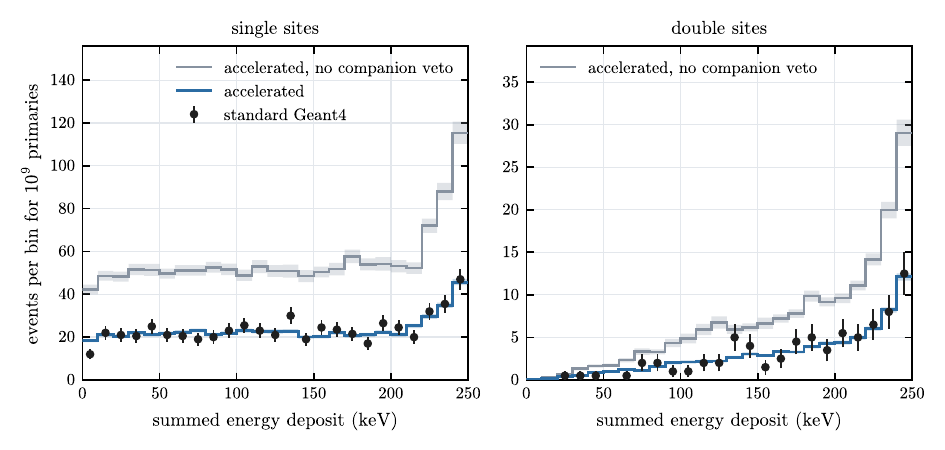}
\caption{$^{60}$Co decays in the inner cryostat vessel, summed deposit below 250\,keV:
single-site (left) and double-site (right) events. Points: standard Geant4, $2\times10^{9}$
decays. Histogram: accelerated simulation, $2\times10^{7}$ decays. Grey: accelerated
simulation without the other particles of the decay as a veto, $5\times10^{6}$ decays; the
rate is 2.35 (single sites) and 2.3 (double sites) times too high. Bins of 10\,keV.}\label{fig:co60}
\end{figure}

The companions matter. Without them, with the two gamma rays treated as independent, the
single-site rate is 2.35 times too high, and the double-site rate 2.3 times, because the
second gamma ray often reaches the xenon as well and vetoes the event
(figure~\ref{fig:co60}). With them the rates agree with standard Geant4
(table~\ref{tab:validation}).

\subsection{Neutrons}

\begin{figure}[t]
\centering
\includegraphics[width=\textwidth]{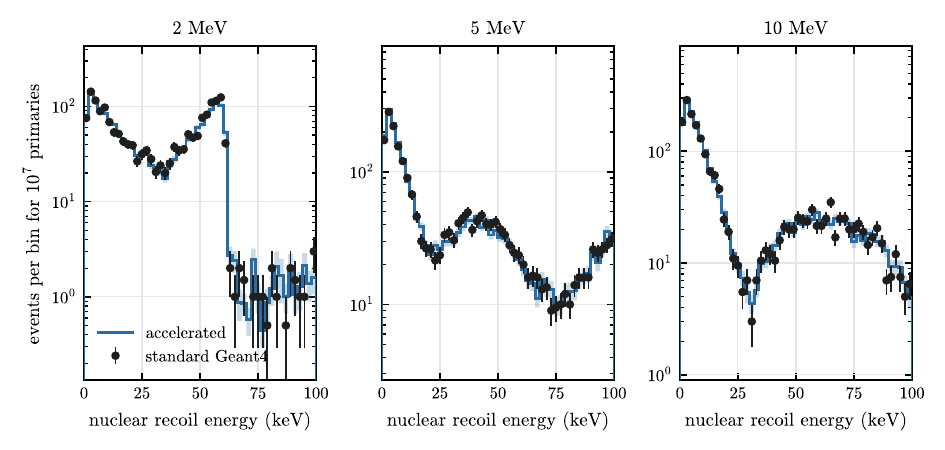}
\caption{Nuclear recoil energy of single-site events in the fiducial volume, for neutrons of
2, 5 and 10\,MeV from the inner vessel. Points: standard Geant4, $2\times10^{7}$ neutrons
each. Histogram: accelerated simulation, $2\times10^{6}$ neutrons each. Bins of 2\,keV.}\label{fig:neutron}
\end{figure}

Neutrons of 2, 5 and 10\,MeV from the inner vessel cover the range of ($\alpha$,n) and
spontaneous fission neutrons. We select events with nuclear recoils only; events in which an
inelastic interaction in the fiducial volume adds an electronic recoil are classified as
mixed and are not part of this comparison. The recoil spectra agree over the full range of 1
to 100\,keV, including the structure of the elastic cross-section of xenon
(figure~\ref{fig:neutron}). At 2\,MeV the largest recoil of a single elastic scatter is
60\,keV; the few events above it (1.2\,\% of the standard single-site events) are present in
both simulations. The single- and double-site rates agree (table~\ref{tab:validation}).
Without the gamma rays of
the neutron interactions as companions the rate at 10\,MeV is 25\,\% too high. The acceleration
factor is 25 to 40 for single and double sites; with 28 to 35\,ms per primary for the accelerated
and 4.2 to 4.4\,ms for the standard simulation the gain in computing time is 4 to 6 (3.6 at
10\,MeV). This is the gain for the rate in the whole
fiducial volume, which comes mostly from its outer centimetres; for single-site events
$1.8\times10^{-4}$ of the neutrons give an event, against $1.6\times10^{-6}$ of the 2.615\,MeV
gamma rays, so that the standard simulation is already efficient. Deeper inside the fiducial
volume the gain is larger (section~\ref{sec:fiducial}).

\subsection{Summary of the validation}\label{sec:summary}

We take as the validation set all single- and double-site ratios of the full method in the
shielded detector (table~\ref{tab:validation}). All 14 agree with one: $\chi^2 = 12.8$ for 14
ratios, and the largest deviation is 2.0 standard deviations (single-site events of $^{60}$Co
from the outer vessel). The identical-physics test in the bare cylinder (table~\ref{tab:bare})
agrees as well. We conclude that the accelerated simulation reproduces standard Geant4 for
single- and double-site events at the level of 1 to 3\,\%, the statistical precision of the
comparison.

\section{Performance}\label{sec:performance}

The gain depends on the geometry, the source and the selection. This section gives three
examples, for sources in the inner vessel: the dependence on the energy of the particle, on the
size of the detector, and on the depth of the fiducial volume.

\subsection{Energy}\label{sec:energy}

\begin{figure}[t]
\centering
\includegraphics[width=0.8\textwidth]{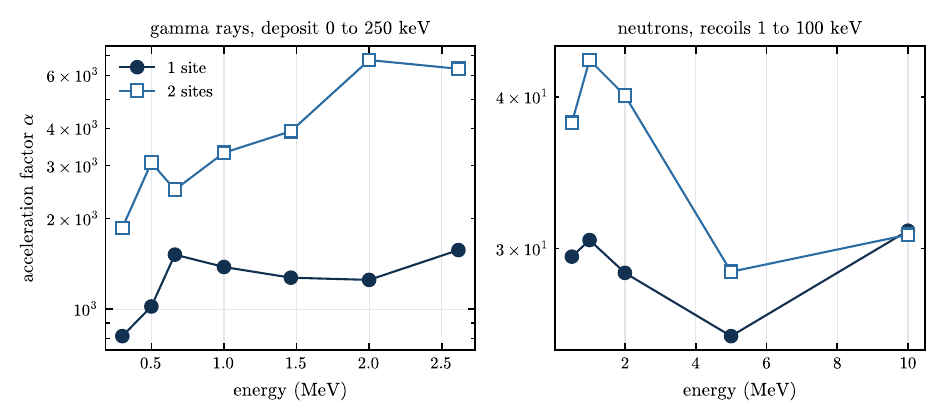}\\[1ex]
\includegraphics[width=0.8\textwidth]{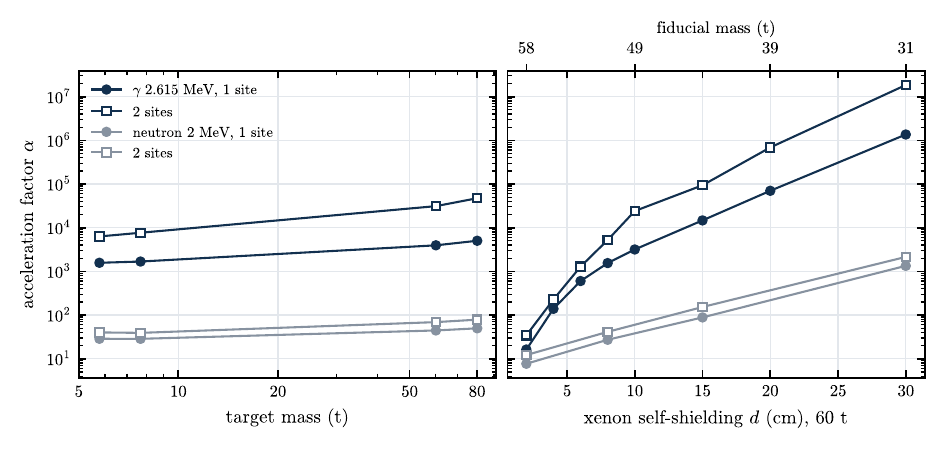}
\caption{Acceleration factor for sources in the inner vessel; gamma rays: summed deposit
below 250\,keV; neutrons: nuclear recoils of 1 to 100\,keV. Top: against the energy of the
particle, in the detector of figure~\ref{fig:geometry}. Bottom left: against the target mass,
for the four detectors of table~\ref{tab:size}. Bottom right: against the xenon
self-shielding $d$ of the 60\,t detector (top axis: fiducial mass). Per point $4\times10^{6}$
gamma rays and $5\times10^{5}$ to $2\times10^{6}$ neutrons ($2\times10^{7}$ gamma rays for the
2.615\,MeV point of the 5.8\,t detector). Filled: single
sites, open: double sites.}\label{fig:perf}
\end{figure}

For single-site events of gamma rays the acceleration factor rises from 810 at 0.3\,MeV to
about 1500 at 0.66\,MeV and stays between 1250 and 1600 up to 2.615\,MeV
(figure~\ref{fig:perf}, top). For double-site events it rises from 1900 at 0.3\,MeV to 6300 to
6700 at 2 to 2.615\,MeV, not monotonically.

The factor does not grow towards low energy, although the attenuation does (mean free path in
the xenon 1.9\,cm at 0.3\,MeV, 9.2\,cm at 2.615\,MeV), because the events come from a different
path. At 2.615\,MeV 91\,\% of the single-site events come from the kernel started at the point
of emission, which forces the whole path, the crossing of the skin included: a small Compton
scatter in the fiducial volume and escape. At 0.3\,MeV this path, with about 15\,cm of active
xenon on the way in and again on the way out, is almost closed (about $10^{-10}$ per primary).
Nearly all single-site events come instead from a passive scatter; in those with the largest
weights the photon crosses the 7\,cm skin without an interaction, scatters in the PTFE behind it to below
250\,keV and is absorbed in the fiducial volume ($p_4 = 1$). The kernel forces only the last
7.8\,cm. The crossing of the skin, an improbable step that is not forced, is left to the walker
(section~\ref{sec:walker}) and limits the gain: the 100 events with the largest weights, out of
$4.7\times10^{6}$, carry half of the rate. Standard Geant4 runs of $2\times10^{9}$ photons confirm the rate
and the path: their single-site rates are
$1.20 \pm 0.15$ times the kernel rate at 0.3\,MeV and $1.04 \pm 0.08$ times at 0.662\,MeV,
consistent with one within the precision of these runs, and at 0.3\,MeV 106 of their 107 single-site events deposit 200 to 250\,keV, as in the kernel.
Forcing or importance splitting in the skin would raise the gain.

For neutrons
the factor is 25 to 31 for single-site events between 0.5 and 10\,MeV (29 to 43 for double
sites), and depends little on
energy: neutrons of all these energies cross the xenon easily, and the kernel gains mainly the
forced interaction in the fiducial volume.

\subsection{Detector size}

We take the target dimensions and fiducial masses of four detectors from the XLZD design
book~\cite{xlzd}: the sizes of XENONnT and LZ, and the nominal and the larger XLZD detector
of 60 and 80\,t. The layers around the target are those of figure~\ref{fig:geometry},
and the xenon self-shielding $d$ of the fiducial volume is the same at all faces of the target.
These are not the actual detector designs. Table~\ref{tab:size} and figure~\ref{fig:perf}
(bottom left) give the acceleration factor. For 2.615\,MeV gamma rays it grows from 1600 to 5000 for
single-site and from 6300 to 47\,000 for double-site events between 5.8 and 80\,t. The fiducial
masses of the design book imply a self-shielding that grows from 7.8\,cm to 11.7\,cm
(table~\ref{tab:size}), and most of the growth comes from it: at fixed size, the 60\,t detector,
the factor for single-site events is 1500 at $d = 8$\,cm, close to the 1600 of the 5.8\,t
detector at 7.8\,cm, and 3200 at 10\,cm (figure~\ref{fig:perf}, bottom right). The time per primary of
the accelerated simulation is about 1\,ms for all four detectors (0.86 to 1.1\,ms). The time per primary of the standard
simulation was measured only for the smallest detector. It is likely larger in the larger ones,
so that with the value of the smallest detector the gain in computing time at 60\,t, about 850
for single-site and 6700 for double-site events, is a lower estimate.
For neutrons the factor grows from 29 to 50.

\begin{table}[t]
\centering
\caption{Acceleration factor $\alpha$ for four target sizes: gamma rays of 2.615\,MeV with a
summed deposit below 250\,keV and neutrons of 2\,MeV with nuclear recoils of 1 to 100\,keV,
sources in the inner vessel; $d$: xenon self-shielding of the fiducial volume; $4\times10^{6}$ gamma rays and $5\times10^{5}$ neutrons per detector
($2\times10^{7}$ and $2\times10^{6}$ for the 5.8\,t detector).}\label{tab:size}
\begin{tabular}{lcccccccc}
\toprule
Target & Target & Fiducial & $d$ & \multicolumn{2}{c}{$\gamma$ 2.615\,MeV} &
  \multicolumn{2}{c}{neutron 2\,MeV} \\
$2R \times H$ (cm) & (t) & (t) & (cm) & 1 site & 2 sites & 1 site & 2 sites \\
\midrule
\tabSize
\bottomrule
\end{tabular}
\end{table}

\subsection{Fiducial volume}\label{sec:fiducial}

The fiducial volume is chosen in the analysis by the background it lets in. In the 60\,t
detector we raised the xenon self-shielding from 2 to 30\,cm, which lowers the fiducial mass
from 58 to 31\,t (figure~\ref{fig:perf}, bottom right). The single-site rate of
2.615\,MeV gamma rays falls by a factor $4\times10^{4}$ over this range, and the acceleration
factor rises from 16 to the order of $10^{6}$ ($1.4\times10^{6}$), and to the order of $10^{7}$ for
double-site events.
The accelerated simulation takes about the same time per primary for every fiducial volume, so that
the deep fiducial volumes, where a standard simulation gives no events at all, need no extra
computing time per primary. The largest factors come from $4\times10^{6}$ primaries and are probably overestimated
(section~\ref{sec:alpha}), but the trend over the eight points is clear. For neutrons the factor rises from 8 to 1300.

The same holds inside one fiducial volume, which matters for the distribution of the events in
it (figure~\ref{fig:single}). In the XENONnT-size detector the acceleration factor per 1\,cm
bin of the depth of a single site below the surface of the fiducial volume rises, for
2.615\,MeV gamma rays, from 1500 in the outer centimetre to $2\times10^{4}$ at 20\,cm and
about $4\times10^{4}$ at 30\,cm, a gain in computing time of 5000 to $10^{4}$ at 20 to 30\,cm; for
2\,MeV neutrons from 24 to 100 and about 300, a gain in computing time of 15 to 40. A map of the accelerated
simulation looks smoother than its precision is, because every primary contributes many
entries of small weight. The precision of a bin is set by its effective number of primaries
$s_1^2/s_2$, with $s_1$ and $s_2$ the sums over the primaries of the score in the bin and of its
square: for $2\times10^{7}$ gamma rays from the inner vessel about $1.5\times10^{4}$ in the outer centimetre
and 50 at 30\,cm depth. The errors of a distribution must therefore be computed per bin from
these sums. Even so, with 50 effective primaries a bin at 30\,cm depth is known to 14\,\%,
whereas the standard simulation with $4\times10^{9}$ primaries expects 0.3 events in it.
The numbers per bin are in the data package.

\section{Conclusions}

We presented \fastmc, a library that adds the variance reduction method of
ref.~\cite{fastmc1} to any Geant4 application, combined with a standard simulation of the
passive materials, extended to neutrons and to decays with several particles. Three of the new
parts are essential in a real detector: the scatters in the passive materials, which give 9 to
42\,\% of the events, the follow-out of particles that leave the xenon and scatter back, and
the companions, without which the $^{60}$Co rate is 2.35 times too high.
With them the accelerated simulation reproduces standard Geant4 for single- and double-site
events of gamma rays, $^{60}$Co and neutrons.

The gain in computing time over standard Geant4 is 400 for single-site and 1600 for double-site
events of 2.615\,MeV gamma rays from the inner vessel in a detector of XENONnT size, and about 4 to 6 for neutrons. It grows
with the self-shielding and with the depth inside the fiducial volume, so that the method is
most useful where the standard simulation gives few or no events: deep fiducial volumes, large
detectors, and distributions inside the fiducial volume. With the definition used here, the
acceleration factor of 1800 quoted in ref.~\cite{fastmc1} becomes 670. The kernel calls take
about a quarter of the time per primary; a comparison with the biasing tools of Geant4 is the
next step.

\begin{acknowledgments}
The author thanks Nikhef (NWO-I) for the use of the Stoomboot computing cluster, on which all
simulations were run.

During the preparation of this manuscript, the author used Claude Code (Anthropic) with the
models Claude Fable~5.2 and Claude Opus~5.5 to support writing and testing the C++ library and
the analysis scripts, running and analysing the simulations, making the figures, drafting
the text and checking the references. The author reviewed, validated and critically assessed
all AI-assisted outputs and takes full responsibility for the content of the manuscript.
\end{acknowledgments}

\end{document}